# Engineering Bound States in the Continuum and Multiple Topological Singularities in Photonic Space-Time Crystals

Junhao Zhao▽, Haoyu Qin▽, Lei Huang, Weixuan Zhang*and Xiangdong Zhang*
Key Laboratory of advanced optoelectronic quantum architecture and measurements of Ministry of Education, Beijing Key Laboratory of Nanophotonics & Ultrafine Optoelectronic Systems, School of Physics, Beijing Institute of Technology, 100081, Beijing, China
▽These authors contributed equally to this work.
*Author to whom any correspondence should be addressed: zhangwx@bit.edu.cn; zhangxd@bit.edu.cn

**ABSTRACT**: Optical bound states in the continuum (BICs) correspond to topological singularities of far-field radiation in photonic crystals (PCs) and play an important role in exploring novel light-matter interactions. To date, studies of optical BICs have focused on time-invariant PCs, which pose substantial challenges for applications required band tunability and manipulation of multiple topological singularities simultaneously. Photonic space-time crystals (PSTCs), whose optical parameters exhibit space-time translational symmetry, possess temporally tunable band structures, providing a potential route to addressing these limitations. However, whether BICs and topological singularities exist in PSTCs and what distinctive properties they possess remain open questions. Here, we develop a systematic method for constructing and controlling BICs and multiple topological singularities in surface-capacitance PSTCs under the traveling-wave modulation. Specifically, we find that, when the phase velocity of space-time modulation in PSTCs is below a critical value, the symmetry-protected BICs in surface-capacitance PCs persist and move to off-symmetry $k$-points. Moreover, by engineering PSTCs with multiple-order traveling-wave modulations, we can generate an array of topological singularities around different band edges. Interestingly, the separation between these topological singularities in the frequency-momentum space can be suitably controlled by the modulation strength and phase velocity, enabling an extremely high-density clustering effect of topological singularities. Furthermore, the existence of topological singularities in PSTCs is verified by full-wave simulations. Our work extends the study of BICs to PSTCs and provides a new approach for constructing tunable photonic devices with multiple topological singularities.

## ■ Introduction

Optical bound states in the continuum (BICs), whose eigenfrequencies reside within the radiation continuum while remaining completely decoupled from radiative channels, have attracted considerable interest in photonics[1, 2]. In particular, optical BICs exhibit ultrahigh quality factors[3], enabling strong local-field enhancement and enhanced light–matter interactions[4-6]. Beyond their resonant properties, BICs in photonic crystals (PCs) are recognized as topological singularities of far-field radiation: the polarization vectors of radiated waves form momentum-space vortices centered at the BIC points[7-9]. These unique properties have enabled a broad range of applications, including low-threshold lasing[10, 11], label-free sensing[5, 12], nonlinear optical processes[13-15], chiral light manipulation[16, 17], and structured beam generation[18-20]. However, existing studies of BICs have been predominantly restricted to spatially periodic PCs, where far-field vortices are controlled through structural parameters, such as lattice geometry, symmetry, and material composition. These approaches provide limited degrees of freedom for dynamically tuning the position of topological singularities. Once fabricated, the operating frequency and momentum are essentially fixed, making the realization of BICs at desired spectral positions highly dependent on repeated fabrication, characterization, and optimization. Moreover, owing to the limited tunability of static structures, simultaneously engineering multiple topological vortices across different bands remains challenging, hindering the development of BIC-based devices requiring reconfigurable or multi-singularity control.

On the other hand, time provides an additional degree of freedom for controlling electromagnetic waves beyond conventional spatial modulation[21-27]. Periodically time-varying material parameters give rise to photonic time crystals (PTCs), where temporal periodicity produces momentum-band structures and novel wave phenomena absent in static PCs[28-31]. When spatial and temporal modulations are simultaneously introduced, photonic space-time crystals (PSTCs) emerge[32], providing a versatile platform for manipulating both frequency and momentum degrees of freedom[33]. Traveling-wave modulation is one of the commonly used methods for introducing space-time modulation[34, 35], enabling vortex-beam microwave lasing[36, 37], pulse compression[38, 39], nonreciprocal transport[40, 41], and other unconventional optical effects[42-45]. Interestingly, by continuously tuning the modulation phase velocity, PSTCs can undergo transitions among different dispersion regimes, accompanied by profound modifications of their band structures[38]. Such tunability suggests a possible route toward dynamically controlling BICs and topological singularities. However, whether the topological nature of BIC-related radiation vortices can survive in space-time periodic systems, and how these topological singularities can be engineered and manipulated, remain unexplored.

Here, we introduce a PSTC platform with multiple traveling-wave surface-capacitance modulations to construct and dynamically control BIC and far-field topological singularities. We first demonstrate that the topological singularities associated with BICs in static PCs can survive in PSTCs. Specifically, when the modulation phase velocity is below a critical value, the symmetry-protected BIC is transformed into an off-symmetry topological vortex in the space-time band structure, whose frequency and momentum positions can be dynamically tuned by the modulation parameters. Furthermore, by incorporating higher-order traveling-wave modulations, we construct multiple topological singularities across different bands and realize their controllable clustering in momentum-frequency space. These results establish PSTCs as a new platform for dynamically engineering photonic topological singularities and provide opportunities for reconfigurable structured-light generation and polarization control.

## ■ Engineering bound states in the continuum in PSTCs

We consider a surface-capacitance PSTC with multiple traveling-wave space-time modulations, as shown in **Fig. 1a**. An infinitely extended PSTC lies in the *x-y* plane, with an air half-space above it. The effective surface capacitance is written as $C(x,y,t)=C_0\sum_{l\in \mathrm{Z}} c_l e^{il(k_M x-\omega_M t)}$, which is uniform along the $y$ direction. Here, $C_0$ is the average capacitance, $c_l$ is the modulation-strength coefficient of the $l^{\text{th}}$-order traveling-wave modulation, $k_M=2\pi/a$ is the spatial modulation wavevector ($a$ is the period along the $x$ direction), and $\omega_M=2\pi/T$ is the angular modulation frequency ($T$ is the temporal modulation period). The frequency and wavevector separations between traveling-wave components of different orders are integer multiples of $(k_M,\omega_M)$, and all components share the same modulation phase velocity $V_p=\omega_M/k_M$. At $V_p=0$, the system is equivalent to a one-dimensional (1D) surface-capacitance PC, whereas, as $V_p$ approaches infinity, it can be regarded as a surface-capacitance PTC[46].

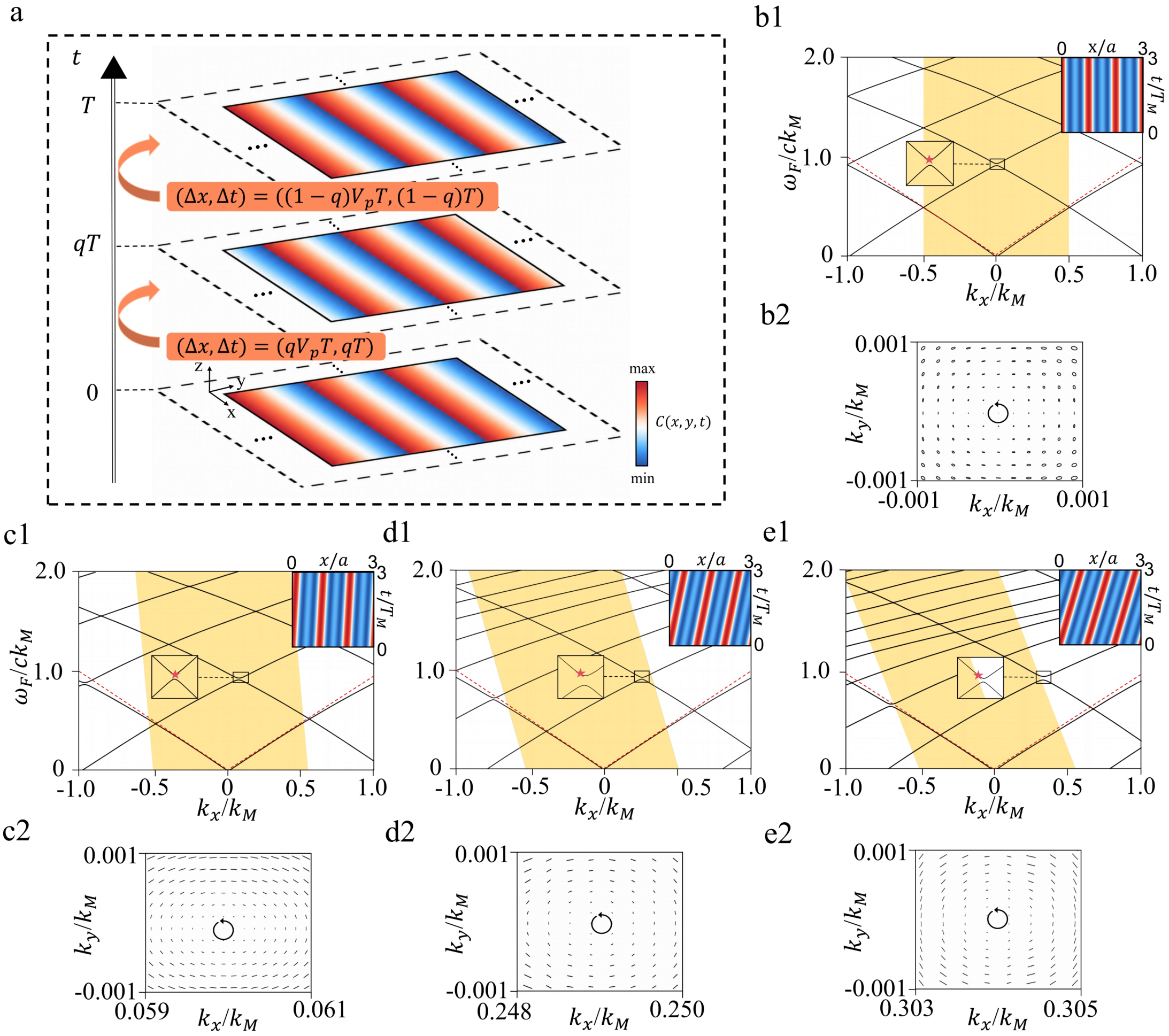

**Fig. 1.** (a) Schematic of the surface-capacitance distribution of an infinitely extended PSTC as a function of space and time. The PSTC lies in the x-y plane and extends infinitely along both $x$ and $y$, with an air half-space above it. Color denotes the magnitude of the surface capacitance. Three snapshots show the surface-capacitance distributions over three spatial periods, and the ribbon arrow indicates the continuous space-time translational symmetry of the system. The spatial and temporal translations $(\Delta x,\Delta t)$ of the capacitance function are characterized by orange arrow. (b) Band structure at $V_p=0$. The upper-right inset shows the magnitude of the capacitance function over three spatial periods as a function of space and time. Here, to show the gradual tilting of the capacitance function as $V_p$ increases, we keep the unit

scale of the vertical axis fixed at $T_M=2\pi/ck_M$, independent of $V_p$. The yellow region denotes the first Brillouin zone, and the red dashed line denotes the light cone. The inset shows the ω-gap, and the star marks the BIC. The lower panel shows the vortex formed by polarization vectors in k space. (c-e) Band structures and the corresponding vortices of the polarization vectors in $k$ space at $V_p=0.05c$, $0.2c$ and $0.25c$.

We next employ the plane-wave expansion method to investigate the evolution of the PSTC band dispersions and their far-field radiation vortices (BICs) at different modulation phase velocities. We note that the capacitance function obeys the discrete spatial translational symmetry $C(x,y,t)=C(x+a,y,t)$ and the discrete temporal translational symmetry $C(x,y,t)=C(x,y,t-T)$ [47]. The system therefore has two space-time translation vectors $R_{i=1,2}=(s_i,\tau_i)$, namely, $R_1=(0,-T)$ and $R_2=(a,0)$. Under this symmetry, the reciprocal basis vectors in momentum-energy space, $K_{i=1,2}=(G_i,\omega_i)$, are $K_1=(0,\omega_M)$ and $K_2=(k_M,0)$, and satisfy $s_iG_j-\tau_i\omega_j=2\pi\delta_{ij}$. According to the Floquet-Bloch theorem[48-50], the electric field of eigenmode can be written as follows:

$$\boldsymbol{E}_{k_x,\omega_F}(x,y,z,t)=e^{i(\omega_F t-k_x x)}\boldsymbol{u}_{k_x,\omega_F}(x,y,z,t), \tag{1}$$

where $k_x$ and $\omega_F$ are the Bloch wavevector and Floquet frequency, respectively. The function $\boldsymbol{u}_{k_x,\omega_F}(x,y,z,t)$ obeys the same space-time translational symmetries as $C(x,y,t)$, namely, $\boldsymbol{u}_{k_x,\omega_F}(x,y,z,t)=\boldsymbol{u}_{k_x,\omega_F}(x+a,y,z,t)$ and $\boldsymbol{u}_{k_x,\omega_F}(x,y,z,t)=\boldsymbol{u}_{k_x,\omega_F}(x,y,z,t-T)$. Therefore, $\boldsymbol{u}_{k_x,\omega_F}(x,y,z,t)$ can be further expanded as:

$$\boldsymbol{u}_{k_x,\omega_F}(x,y,z,t)=\sum_{m,n}\tilde{\boldsymbol{u}}_{m,\mathrm{n}}(y,z)e^{i(m\omega_M t-nk_M x)}. \tag{2}$$

It is important to note that our system additionally obeys the continuous space-time translational symmetry $C(x,y,t)=C(x+qa,y,t+qa/V_p)$, where $q$ is an arbitrary real number, as illustrated in **Fig. 1a**. It can be shown that the condition $m=n$ must be satisfied for $\tilde{u}_{m,n}(y,z)\neq 0$ in Eq. (2) (see **Section A in Supporting Information (SI)** for the detailed proof). Consequently, $u_{k_x,\omega_F}(x,y,z,t)$ can be written as

$$\boldsymbol{u}_{k_x,\omega_F}(x,y,z,t)=\sum_{n}\tilde{\boldsymbol{u}}_{n}(y,z)e^{i(n\omega_M t-nk_M x)}. \tag{3}$$

In addition, due to the fact that the surface capacitance is uniform along the $y$ direction and the half-space above the PSTC is homogeneous air, the distribution of eigenfields along $y$- and $z$-axes should proportional to $e^{-\gamma_n z}e^{-ik_y y}$ with $\gamma_n$ and $k_y$ being the corresponding wavevectors. Thus, substituting Eq. (3) into Eq. (1), the eigen-field can finally be expressed as a superposition of quasi-plane waves:

$$\boldsymbol{E}(x,y,z,t)=\sum_{n}\boldsymbol{E}_{\boldsymbol{n}}e^{-\gamma_n z}e^{-ik_y y}e^{i(\omega_n t-k_{x,n}x)}. \tag{4}$$

Here, $n$ denotes the Floquet-Bloch order of a quasi-plane wave. The quantities $\omega_n=\omega_F+n\omega_M$ and $k_{x,n}=k_x+nk_M$ are, respectively, the frequency and wavevector of the $n^{\mathrm{th}}$-order quasi-plane wave. $\boldsymbol{E_n}=(E_{nx}, E_{ny}, E_{nz})$ is its polarization eigen-vector. Furthermore, the z-axis wavevector can be expressed as $\gamma_n=\sqrt{{k_{x,n}}^2+{k_y}^2-\left(\frac{\omega_n}{c}\right)^2}$. When ${k_{x,n}}^2+{k_y}^2<\left(\frac{\omega_n}{c}\right)^2$, $\gamma_n$ is imaginary and the corresponding quasi-plane wave can radiate into free space. When ${k_{x,n}}^2+{k_y}^2>\left(\frac{\omega_n}{c}\right)^2$, $\gamma_n$ is purely real and the corresponding quasi-plane wave is non-radiative. We refer to the $n^{\text{th}}$-order quasi-plane wave of each mode as the $n^{\text{th}}$-order diffraction channel. A channel that can radiate into free space is termed an open channel. Otherwise, it is termed a bound channel. At the effective capacitive surface ($z=0$), the electromagnetic fields satisfy the boundary condition $\hat{z}\times\boldsymbol{H}=d[C(x,y,t)E_T]/dt$, where $\boldsymbol{H}=(H_x, H_y, H_z)$ is the magnetic-field vector and $\boldsymbol{E_T}=(E_x, E_y,0)$ is the projection of the electric field onto the transverse plane. Substituting Eq. (4) into this surface-capacitance boundary condition and combining it with Maxwell's equations, we can obtain the band structure of the PSTC and the polarization vectors of all quasi-plane-wave orders (see **Section B in SI** for the detailed theoretical derivation).

## ■ Results

We now use the above theory to investigate the evolution of the band structure and far-field radiation of Floquet-Bloch eigenmodes in PSTCs. We first consider a PSTC containing only $1^{\text{st}}$- and $2^{\text{nd}}$-order surface-capacitance modulations ($c_1=0.12$, $c_2=0.08$, and $C_0=0.4$ pF). **Fig. 1b1** shows the band structure at $k_y=0$, $V_p=0$ and $k_M=10\ m^{-1}$, such that the system returns to a PC with spatial periodicity only. The upper-right inset shows the capacitance function over three spatial periods as a function of $x$ and $t$. At this point, the surface capacitance varies periodically in space but remains uniform in time. The yellow region denotes the first Brillouin zone, and the red dashed line denotes the light cone. Importantly, periodic capacitance modulation induces Bragg scattering and couples surface waves whose wavevectors differ by integer multiples of the reciprocal vector. The band structure can therefore be understood as the result of replicating the static dispersion curves, which have approximately parabolic profiles, through translations by the reciprocal vector $(k_M,\omega_M)$[51], with bandgaps opened at their crossings by surface-wave coupling. The coupling strength is directly related to the Fourier coefficients of the surface capacitance. Specifically, we define the dispersion branch translated to the positive (negative) direction by $n$ reciprocal vectors as the $-n^{\text{th}}$ ($+n^{\text{th}}$) - order dispersion branch. Specifically, the inset shows that a pronounced bandgap opens at $k_x/k_M=0$ and $\omega_F/ck_M=0.92$ (see the inset for the enlarged plot). This bandgap can be understood as arising from the coupling, induced by the $2^{\text{nd}}$-order capacitance modulation, between the $-1^{\text{st}}$-order and $+1^{\text{st}}$-order dispersion branches after they cross in the first Brillouin zone. The extent to which different bandgaps open is directly related to the order of the introduced modulation: at a crossing between the $N_1{}^{\text{th}}$-order and $N_2{}^{\text{th}}$-order dispersion branches, the bandgap size $\Delta_{gap}$ depends on the magnitude of $c_{N_2-N_1}$. Consequently, because $c_{N>2}=0$, no appreciable bandgaps open at the band crossings above this bandgap (see **Section C in SI** for a detailed theoretical proof). The star at $(k_x/k_M,\omega_F/ck_M)=(0,0.93)$ in the inset marks a symmetry-protected BIC mode. To illustrate this BIC, we calculate the electric-eigenfield in the $0^{th}$-order channel for modes in its vicinity and plot the result in **Fig. 1b2**. It is shown that the radiation intensity vanishes at this mode, while the polarization vectors of the surrounding modes form a vortex with a topological charge of +1. Because all remaining channels of this mode are bound channels, the mode does not radiate energy into free space, corresponding to a symmetry-protected BIC.

We then introduce temporal modulation by increasing $\omega_M$ while keeping the spatial modulation wavevector fixed. **Fig. 1c1** shows the band structure at the relatively low modulation phase velocity $V_p=0.05c$, where the bandgap induced by the $2^{nd}$-order space-time capacitance modulation still exists (see the inset). The surface capacitance plotted in the inset now evolves with both space and time. The whole bands repeat along the reciprocal vector, while the first Brillouin zone becomes tilted. It is noted that temporal modulation breaks the mirror symmetry $C(x,y,t)=C(-x,y,t)$ of the purely spatially modulated system, while preserving the space-time inversion symmetry $C(x,y,t)=C(-x,y,-t)$ [47]. Consequently, the spectrum is no longer symmetric about $k_x=0$ and instead retains only inversion symmetry about the origin. We subsequently increase $V_p$ further while keeping the spatial period fixed. **Figs. 1d1 and 1e1** show the band structures at $V_p=0.2c$ and $0.25c$. As the modulation phase velocity increases, the bandgap induced by the $2^{nd}$-order space-time capacitance modulation remains open. Moreover, because the band structure results from translated and coupled replicas of the static dispersion, tilting the reciprocal vector with increased $V_p$ causes the crossings between dispersion branches of different orders to become progressively clustered. All the gaps shown above are frequency gaps, within which the electromagnetic fields decay exponentially along the propagation direction. It is worth emphasizing that the band structures of our surface PSTC exhibit completely different features with that of previously reported bulky PSTCs[38]. In particular, the band structure of bulky PSTCs supports only frequency gaps when $V_p<c$[38]. And, at $V_p=c$, the dispersion branches overlap completely because the static band dispersion is linear. When $V_p>c$, the frequency gaps are completely converted into $k$-gaps. In contrast, as the modulation phase velocity increases, the higher-order dispersion branches in our surface PSTC approach one another but never overlap completely. Consequently, there is no sharply defined modulation phase velocity at which the frequency gaps are converted entirely into $k$-gaps. Instead, as temporal modulation gradually becomes dominant, the band structure evolves from the coexistence of $k$-gaps and $\omega$-gaps to a regime containing only $k$-gaps (see **Section D in SI** for the band evolution at higher modulation phase velocities). This distinct behavior originates from the surface modulation employed here, for which the static surface wave has an approximately parabolic dispersion.

To further explore whether topological vortex exists in PSTCs, in **Figs. 1c2, 1d2, and 1e2**, we calculate the far-field polarizations of eigenmodes near the band edges around the modes marked by stars in **the insets of Figs. 1c1, 1d1, and 1e1**. Importantly, as the modulation phase velocity increases, the topological vortex persists. Spatiotemporal modulation then breaks the x-mirror symmetry, and the electric-field strengths in the different channels of this mode are no longer odd parity. However, the y -mirror symmetry and the combined transformation $(x,t)\rightarrow(-x, -t)$ remain. Denoting the zeroth-order far-field components by $c_x=E_{x,0}$ and $c_y=E_{y,0}$, the y-mirror symmetry gives

$$c_x(k_x,-k_y)=-c_x(k_x,k_y), \quad c_y(k_x,-k_y)=c_y(k_x,k_y). \tag{5}$$

Therefore, $c_x=0$ still holds along $k_y=0$. However, this symmetry alone does not guarantee $c_y=0$. The latter requires the radiation-cancellation condition to be satisfied. Specifically, let $E_{y,n}$ be the eigen-field coefficient of order $n$ and $\omega_F$ the eigen-quasi-angular frequency. According to Eq. S17 in the Supporting Information, the zeroth-order eigen-equation can be written as

$$(\gamma_0-\mu_0 \omega_F^2 C_0)E_{y,0}=\mu_0\omega_F^2 C_0 A_0. \tag{6}$$

Here, $A_0=c_1(E_{y,-1}+E_{y,1})+c_2(E_{y,-2}+E_{y,2})$. A BIC requires $E_{y,0}=0$, so $A_0=0$ must hold, equaling to $c_1(E_{y,-1}+E_{y,1})+c_2(E_{y,-2}+E_{y,2})=0$. In the static case, $E_{y,-n}=-E_{y,n}$, and each pair of harmonics cancels separately. After modulation is introduced, the positive- and negative-order terms no longer cancel pairwise. Nevertheless, the terms in the above expression can still cancel completely at $k_x\neq 0$ after being coupled into the same zeroth-order channel by space-time modulation. This supports the interpretation that the BIC in PSTCs arises from destructive interference between complex amplitudes of different space-time Floquet channels.

Space-time modulation makes the modal eigenfield a superposition of plane waves at different frequencies in different space-time channels, the zeroth-order far-field components ($c_x=E_{x,0}$ and $c_y=E_{y,0}$) can still be used to define the winding number of polarization vortex in the zeroth-order channel. In this case, we use the Stokes parameters to define the angle $\theta$ between the major axis of the polarization ellipse and the $x$ axis[7]:

$$S_1= |c_x|^2 - |c_y|^2, \quad S_2= 2\, Re(c_x c_y{}^*), \quad \theta= \frac{1}{2}arg(S_1 + iS_2). \tag{7}$$

By continuously unwrapping the polarization angle along a counterclockwise closed path C, we define the winding number of polarization vortex in the zeroth-order channel

$$q = \frac{1}{2\pi}\oint_C d\theta = \frac{1}{4\pi}\oint_C d\, arg(S_1 + iS_2). \tag{8}$$

Calculations show that all of these BICs in PSTCs carry a +1 topological charge. Furthermore, our system can also support polarization vortex carrying a topological charge of −1 by tuning the parameters, as demonstrated in **Section E in SI.** If we further increase the modulation phase velocity, the topological vortex always exists and continues to shift within the bands. When the modulation phase velocity is larger than a critical value ($V_p = 0.812c$), such topological charge +1 meets and cancels with the other topological charge -1 (see **Section F in SI** for the evolution of the topological vortex at higher modulation phase velocities).

We next perform the first-principle full-wave simulations using the finite-element method to verify the existence of topological vortex in PSTC (with $V_p=0.2c$). For this purpose, we compare the excitation characteristics of a mode with $(k_x/k_M,\omega_F/ck_M)=(0.25,0.921)$, which is very close to the topological vortex $(k_x/k_M,\omega_F/ck_M)=(0.249,0.923)$, with those of two representative modes at $(k_x/k_M,\omega_F/ck_M)=(0.2,0.964)$ and $(0.5,1.085)$ that are on two sides and far from the topological vortex. Specifically, we excite the PSTC mode for an extended duration through its $0^{th}$-order radiation channel and, after switching off the excitation source, continuously sample the temporal evolution of the electric field at the PSTC. A Fourier transform of the sampled electric field $E_y(x,y,0,t)$ yields $E_{ny}$, directly revealing the field-intensity information of the channels excited in the frequency spectrum (See **Section G in SI** for details of the simulation and data-processing procedures). Importantly, all signals are sampled in the near-field at $z=0$, which allows us to obtain the corresponding $E_{ny}$ information for both the open channels (${k_{x,n}}^2+{k_y}^2<\left(\frac{\omega_n}{c}\right)^2$) and bound channels (${k_{x,n}}^2+{k_y}^2>\left(\frac{\omega_n}{c}\right)^2$). The red bars in **Figs. 2a-c** show the electric-field intensities from the $-4^{th}$ to $+4^{th}$ channels for the three modes, whose positions in the spectrum are indicated by the arrows in insets. Furthermore, we theoretically calculate the eigenfields $E_{ny}$ of the three modes, as shown by the blue bars in **Figs. 2a-c**, where the full-wave simulations are nearly identical to the corresponding eigenfield results, confirming the accuracy of the mode excitation and the correctness of the theoretical model. **Fig. 2a** corresponds to the mode at $(k_x/k_M,\omega_F/ck_M)=(0.2,0.964)$ with a momentum much smaller than that of the radiation singularity. This mode has strong field intensities $E_{ny}$ mainly in the $-1^{st}$ and $+1^{st}$ channels, with fractions of 82.1% and 11.3%, respectively. The $0^{th}$ and $+2^{nd}$ channels have smaller field intensities, with fractions of 2.87% and 1.44%. Here, the field-intensity fraction in the $n^{th}$-order channel is defined as $p_n=\frac{|E_{ny}|}{\sum_{4\geq n\geq -4}|E_{ny}|}$. This is because, as $c_{l\geq 1}$ approaches zero, the mode can be regarded as being formed by the coupling between the surface-wave mode on the $-1^{st}$-order dispersion branch near $(k_x/k_M,\omega_F/ck_M)=(0.2,0.964)$ and the mode on the $+1^{st}$-order dispersion branch. Because the mode lies predominantly on the $-1^{st}$-order dispersion branch, the $-1^{st}$ channel accounts for the main field-intensity fraction. **Fig. 2b** corresponds to the mode at $(k_x/k_M,\omega_F/ck_M)=(0.25,0.921)$ near the radiation singularity. It should be emphasized that this mode can be excited because it lies not perfectly matched to the topological singularity. It can therefore couple to a free-space plane wave and be effectively excited and observed. The fractions of the field intensity $E_{ny}$ in its $+1^{st}$- and $-1^{st}$-order channels are 47.1% and 45.8%, and dominate its spectral composition. Furthermore, the field intensity in the $0^{th}$-order channel is extremely weak, indicating the rapid attenuation of the radiation field intensity near the radiation singularity. **Fig. 2c** corresponds to the mode at $(k_x/k_M,\omega_F/ck_M)=(0.5,1.085)$ with a momentum much greater than that of the radiation singularity. Its $E_{ny}$ is concentrated mainly in the $+1^{st}$-order channel, and the $0^{th}$-order channel component is significantly larger than that of the mode much closer to topological vortex in Fig. 2b. Furthermore, in **Section G in SI**, we also calculated the electric-field intensities from the -4th to +4th channels for the two modes at $(k_x/k_M,\omega_F/ck_M)=(0.3,0.951)$ and $(0.4,1.022)$ to illustrate the local variation in radiation around the BIC. These numerical simulations clearly demonstrate the existence of topological vortex in PSTCs.

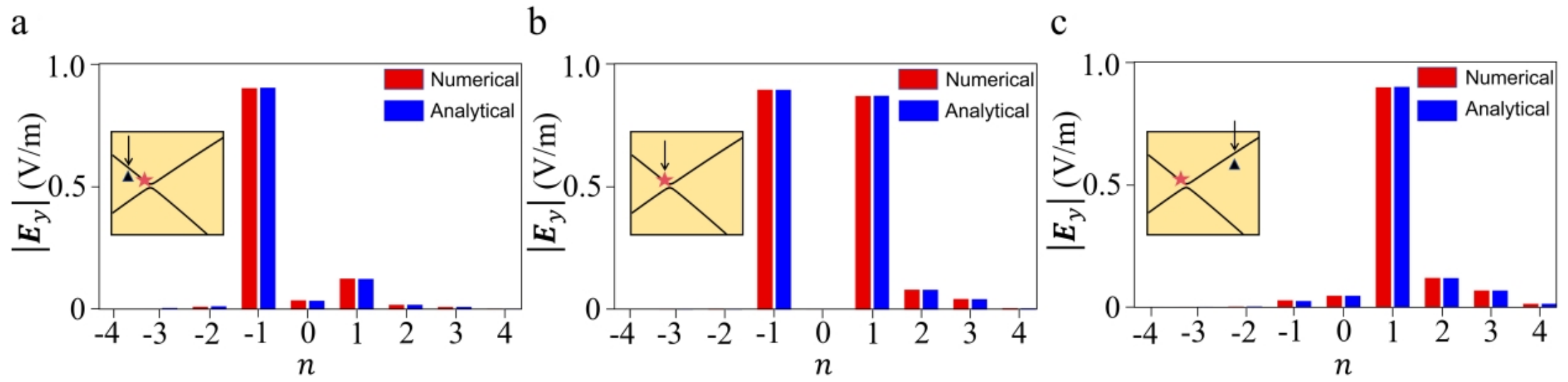

**Fig. 2.** (a-c) Field intensities from the $-4^{th}$ to $+4^{th}$ channels for three modes near the polarization vortex. Red bars show the results obtained from the full-wave simulations. The field intensity in the $0^{th}$-order channel decreases as the radiation singularity is approached and is nearly zero in (b). Blue bars show the results of the eigenmode calculation. The two sets of results are nearly identical, confirming the correctness of the theory. The inset shows the local band structure at $V_p$=0.2c; the star marks the center of the polarization vortex, while the black arrows and triangular symbols indicate the positions of the three modes on the band structure.

In the above section, we have considered PSTCs containing only $1^{st}$- and $2^{nd}$-order surface-capacitance modulations, which support a topological vortex near the low-frequency bands. Next, we introduce much higher-order traveling-wave modulations, and investigate the generation and manipulation of multiple topological vortices induced by the couplings between the $-1^{st}$-order dispersion branch and other higher-order dispersion branches.

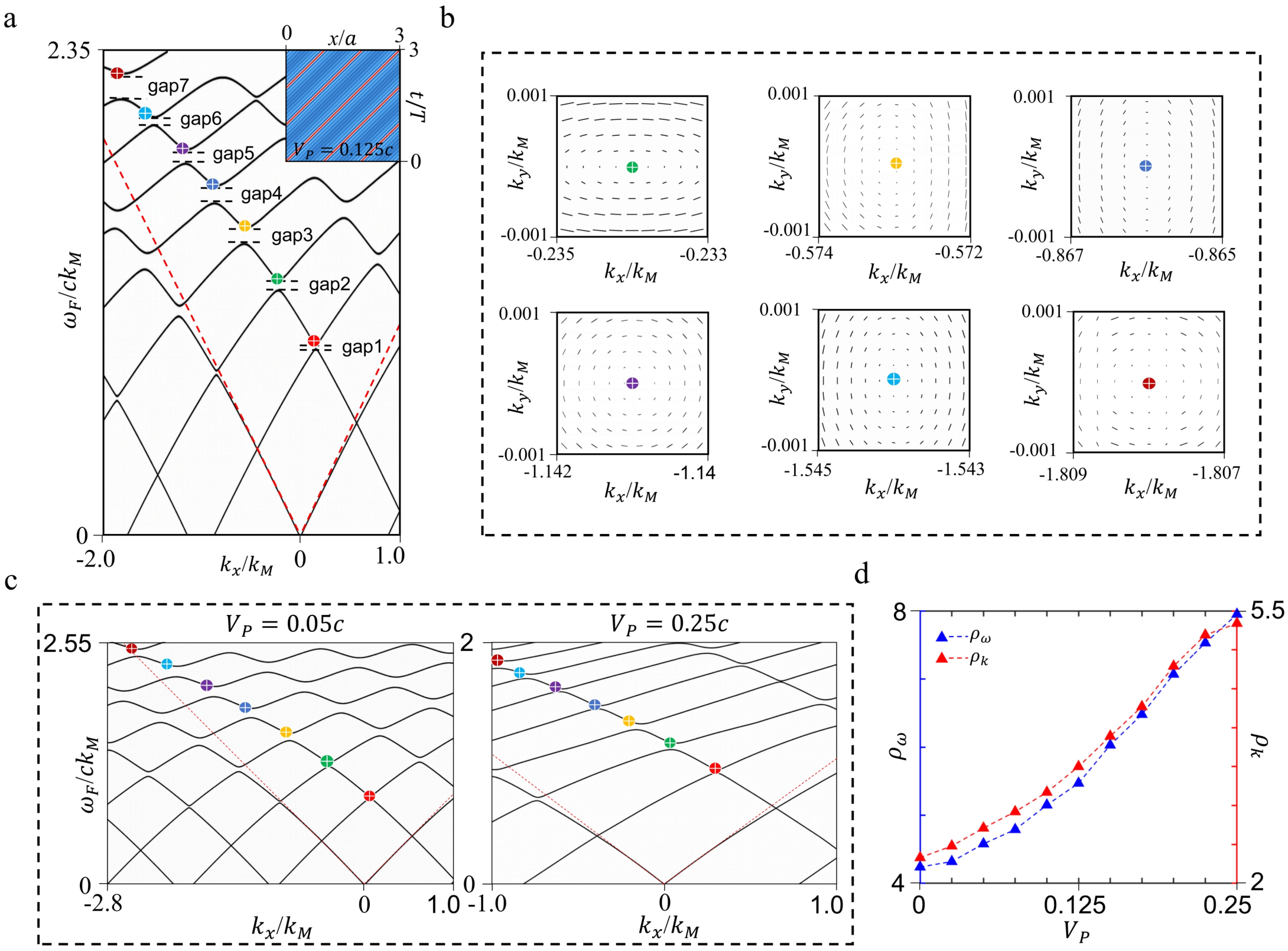

**Fig. 3.** (a) Band structure of the PSTC under higher-order modulation, in which $V_p$=0.125c. The red dashed line denotes the light cone. Higher-order modulation couples dispersion branches of different orders and opens multiple frequency bandgaps at their crossings. The inset shows the capacitance function under higher-order modulation, which exhibits dense space-time oscillations. (b) Far-field polarization distributions in the $0^{th}$-order radiation channel for modes near gap2-gap7. A polarization vortex with a topological charge of +1 forms around each radiation singularity, producing a vortex array in $k$ space. (c) Band structure of the PSTC under higher-order modulation with $V_p$=0.05$c$ and 0.25$c$. All seven radiation singularities remain near the bandgaps, and different colors marked their positions in the figure. (d) Densities of topological singularities per unit frequency, $\rho_\omega$ (blue triangles), and per unit wave vector, $\rho_k$ (red triangles), as functions of the modulation phase velocity $V_p$. The simultaneous increase in $\rho_\omega$ and $\rho_k$ with $V_p$ indicates that the seven topological singularities become progressively more densely distributed in the ω-k plane.

We consider a PSTC with an average capacitance being $C_0$=0.4 pF and the traveling-wave modulation coefficients being $c_1$=0.12, $c_{2,3,4,5,6}$= 0.08, and $c_{7,8}$=0.07 . In addition, the modulation phase velocity is set as $V_p$=0.125$c$ and the spatial modulation wavevector is $k_M$=10 $m^{-1}$. We then calculate the corresponding band structure and plot it in **Fig. 3a**. The red dashed line denotes the light cone. The upper-right inset schematically shows the surface-capacitance function as functions of space and time. It is shown that the dense space-time oscillations emerge after the higher-order modulations are introduced. We note that, with the existence of the higher-order modulation $C_{n+1}$, the $-1^{st}$-order dispersion branch can couple to the $n^{th}$-order dispersion branch, opening an appreciable bandgap, denoted gap-$n$, near their crossing. Consequently, seven pronounced bandgaps, marked by gap1 to gap7 in **Fig. 3a**, open at the corresponding band crossings. Then, we calculate the eigen-field in the 0th-order channel for the modes near each band edge and plot the representative results for gap2-gap7 in **Fig. 3b**. Notably, a topological vortex with a topological charge of +1 appears near every bandgap. These singularities are marked in different colors in the figure. However, not all modes with singularities are BICs due to multiple radiation channels are present. Table 1 shows the open channels of these seven modes. As the modulation phase velocity $V_p$ increases, the radiation singularity near gap1 retains only one open channel, namely the zeroth-order channel, and is a genuine BIC. Modes at the higher frequencies have multiple open channels and only the zeroth-order radiation channel possess radiation singularity.

| Radiative channels | $V_p = 0$ | $V_p = 0.05c$ | $V_p = 0.125c$ | $V_p = 0.25c$ | BIC status |
| --- | --- | --- | --- | --- | --- |
| gap1 | $0^{th}$ | $0^{th}$ | $0^{th}$ | $0^{th}$ | Yes |
| gap2 | $0^{th}$, $1^{st}$ | $0^{th}$, $1^{st}$ | $0^{th}$, $1^{st}$ | $0^{th}$, $1^{st}$ | No |
| gap3 | $0^{th}$, $1^{st}$, $2^{nd}$ | $0^{th}$, $1^{st}$, $2^{nd}$ | $0^{th}$, $1^{st}$, $2^{nd}$ | $0^{th}$, $1^{st}$ | No |
| gap4 | $0^{th}$, $1^{st}$, $2^{nd}$, $3^{rd}$ | $0^{th}$, $1^{st}$, $2^{nd}$, $3^{rd}$ | $0^{th}$, $1^{st}$, $2^{nd}$ | $0^{th}$, $1^{st}$, $2^{nd}$ | No |
| gap5 | $0^{th}$, $1^{st}$, $2^{nd}$, $3^{rd}$, $4^{th}$ | $0^{th}$, $1^{st}$, $2^{nd}$, $3^{rd}$ | $0^{th}$, $1^{st}$, $2^{nd}$, $3^{rd}$ | $0^{th}$, $1^{st}$, $2^{nd}$ | No |
| gap6 | $0^{th}$, $1^{st}$, $2^{nd}$, $3^{rd}$ | $0^{th}$, $1^{st}$, $2^{nd}$, $3^{rd}$, $4^{th}$ | $0^{th}$, $1^{st}$, $2^{nd}$, $3^{rd}$ | $0^{th}$, $1^{st}$, $2^{nd}$ | No |
| gap7 | $0^{th}$, $1^{st}$, $2^{nd}$, $3^{rd}$, $4^{th}$ | $0^{th}$, $1^{st}$, $2^{nd}$, $3^{rd}$, $4^{th}$ | $0^{th}$, $1^{st}$, $2^{nd}$, $3^{rd}$, $4^{th}$ | $0^{th}$, $1^{st}$, $2^{nd}$, $3^{rd}$ | No |

**Table 1.** The open channels of these seven radiation singularities (or the BIC) as the modulation phase velocity increases.

Moreover, we also verify the existence of these topological vortices using full-wave simulations (See **Section H in SI** for details of the simulation and data-processing procedures). These results show that, by engineering the space-time capacitance modulation, we can control the generation of multiple topological vortices through the coupling of the $-1^{st}$-order with multi-order dispersion branches, thereby realizing a dense arrangement of vortices within a finite region of $\omega$-$k$ space.

Furthermore, we calculate the band structures of PSTCs with other two modulation phase velocities, $V_p$=0.05c and 0.25c, and plot them in **Fig. 3c**. In these cases, we find that all seven topological singularities remain near the band edges, and their positions are marked by dots with different colors. Notably, as $V_p$ gradually increases, these topological vortices progressively assemble in $\omega$-$k$ plane, giving rise to a novel clustering effect of multiple topological vortices. To quantitatively characterize this phenomenon, we define the density of topological singularities per unit wave vector as $\rho_k=\frac{7}{k_{x1}/k_M-k_{x7}/k_M}$ and that per unit frequency $\rho_\omega=\frac{7}{\omega_{F7}/ck_M-\omega_{F1}/ck_M}$. Here, $(k_{x1}/k_M,\omega_{F1}/ck_M)$ and $(k_{x7}/k_M,\omega_{F7}/ck_M)$ denote the positions of the topological singularities near gap1 and gap7, respectively. **Fig. 3d** plots the variations of $\rho_k$ and $\rho_\omega$ as a function of $V_p$. It is shown that as $V_p$ increases, both quantities increase progressively, indicating that the topological singularities become more densely distributed in $\omega$-$k$ plane. This phenomenon means that we can freely cluster (or separate) topological vortices by increasing (or decreasing) the modulation phase velocity $V_p$, thereby realizing multiple topological vortices with a controllable density. It is worth noting that, in contrast to previous approaches that control topological vortices on a single band of PCs [7, 52], our system controls topological vortices on different bands, providing a new approach and degree of freedom for the far-field control.

## ■ CONCLUSION

In summary, we have proposed a PSTC with multiple traveling-wave surface-capacitance modulations and constructed dynamically tunable far-field polarization vortices in momentum space. By constructing low-order capacitance modulation, we create an individual polarization vortex at the $\Gamma$ point, which remains robust under continuous space-time modulation. By tuning $V_p$, we demonstrate its continuous evolution in momentum space, and by exciting the mode in full-wave simulations and examining its radiation field, we verify the existence of the topological vortex. It is noted that the physical mechanism for realizing PSTC BICs is distinct from that of conventional BICs in PCs, through destructive interference among plane waves with both different frequencies and wavevectors in different space-time Floquet channels. Furthermore, we introduce higher-order modulation to open multiple bandgaps in the spectrum and construct multiple radiation singularities, and demonstrate that these topological charges can be clustered by tuning $V_p$. This result shows that radiation singularities in PSTCs inherit the fundamental topological protection of polarization vortex while acquiring dynamical tunability that is difficult to achieve in static structures. Moreover, we demonstrate the ability to simultaneously tune the positions and relative spacings of multiple polarization singularities on different bands by varying only the temporal modulation frequency without redesigning the spatial structure and modulation Fourier coefficients. For experimental realization, several existing studies of time-varying metasurfaces provide a concrete foundation for implementing our scheme at microwave frequencies. Electrically tuning the effective surface capacitance, combined with spatial phase control, offers a practical route to realizing the required traveling-wave modulation[36, 37, 53]. Specifically, varactor diode arrays[54, 55], traveling-wave feed networks[56-58], or programmable metasurface unit cells[59-62] can be used to synthesize surface-capacitance modulations with prescribed phase velocities and Fourier orders, thereby realizing the multiple traveling-wave space-time modulation proposed here. Overall, this work proposes a new mechanism for dynamically constructing and controlling polarization vortices and provides a new theoretical framework and implementation route for reconfigurable vector optical-field control and dynamic topological photonic devices.

# ■ ASSOCIATED CONTENT

## Supporting Information

The Supporting Information is available free of charge on the ACS Publications website.

Supporting Information: Interdependence of wavevector and frequency in a photonic space-time crystal under multiple traveling-wave modulation(Section A); Theoretical framework for calculating the eigenmodes of photonic space-time crystals(Section B); Relationship between the capacitance-modulation strength coefficient $c_l$ and the bandgap size(Section C); Evolution of the band structure at higher modulation phase velocities(Section D); BIC with -1 topological charge(Section E); Evolution of topological charges at higher modulation phase velocities(Section F); Numerical full-wave simulation and data-processing methods(Section G); Verification of topological vortices under higher-order modulation(Section H)(PDF).

# ■ AUTHOR INFORMATION

## Corresponding Author

**Weixuan Zhang** − Key Laboratory of Advanced Optoelectronic Quantum Architecture and Measurements of Ministry of Education, Beijing Key Laboratory of Nanophotonics, Ultrafine Optoelectronic Systems, School of Physics, Beijing Institute of Technology, Beijing 100081, People’s Republic of China; Email: zhangwx@bit.edu.cn

**Xiangdong Zhang** − Key Laboratory of Advanced Optoelectronic Quantum Architecture and Measurements of Ministry of Education, Beijing Key Laboratory of Nanophotonics, Ultrafine Optoelectronic Systems, School of Physics, Beijing Institute of Technology, Beijing 100081, People’s Republic of China; orcid.org/0000-0002-7725-8814; Email: zhangxd@bit.edu.cn

## Authors

**Junhao Zhao** − Key Laboratory of Advanced Optoelectronic Quantum Architecture and Measurements of Ministry of Education, Beijing Key Laboratory of Nanophotonics, Ultrafine Optoelectronic Systems, School of Physics, Beijing Institute of Technology, Beijing 100081, People’s Republic of China;

**Haoyu Qin** − Key Laboratory of Advanced Optoelectronic Quantum Architecture and Measurements of Ministry of Education, Beijing Key Laboratory of Nanophotonics, Ultrafine Optoelectronic Systems, School of Physics, Beijing Institute of Technology, Beijing 100081, People’s Republic of China;

**Lei Huang** − Key Laboratory of Advanced Optoelectronic Quantum Architecture and Measurements of Ministry of Education, Beijing Key Laboratory of Nanophotonics, Ultrafine Optoelectronic Systems, School of Physics, Beijing Institute of Technology, Beijing 100081, People’s Republic of China;

## Author Contributions

* These authors contributed equally to this work. The manuscript was written through contributions of all authors. All authors read and approved the final manuscript.

**Funding**

This work is supported by the National Key R & D Program of China under Grant No. 2022YFA1404900, National Natural Science Foundation of China No. 12422411 and No. 12674001, and Beijing Natural Science Foundation No. 1242027.

**Notes**

The authors declare no competing financial interest.

## ■ REFERENCE